\documentclass[a4paper,12pt]{article}

\usepackage[T2A]{fontenc} 
\usepackage[cp1251]{inputenc} 
\usepackage[russian, english]{babel} 
\usepackage{mathtext} 
\usepackage[dvips]{graphicx} 
 \usepackage{epsfig} 
\usepackage{amsmath} 
\usepackage{amssymb}
\usepackage{indentfirst} 
\usepackage[format=hang, justification=justified, font=small, labelsep=period]{caption} 
\usepackage{subcaption}
\usepackage{tensor} 
\usepackage{bm} 
\usepackage[dvipsnames]{xcolor} 
\usepackage{ulem} 
\usepackage[unicode]{hyperref} 
\hypersetup{hypertexnames=false, colorlinks=true, linkcolor=BlueViolet, citecolor=ForestGreen, urlcolor=blue, linktoc=all, bookmarksopen=true}
\usepackage{titlesec}
\titlelabel{\thetitle.\quad} 
\usepackage{multirow} 
\usepackage{cellspace}
\DeclareMathOperator{\re}{Re}

\allowdisplaybreaks 

\begin{document}
\begin{titlepage}
\title{Production of $f_2 (1270)$ meson in $e^+ e^-$ annihilation}
\author{A.\,I. Milstein$^{a, b,}$\footnote{a.i.milstein@inp.nsk.su} \ and A.\,S. Rudenko$^{a, b,}$\footnote{a.s.rudenko@inp.nsk.su}}
\date{}

\maketitle
\begin{center}
$^a${Budker Institute of Nuclear Physics of SB RAS, 630090 Novosibirsk, Russia} \\
$^b${Novosibirsk State University, 630090 Novosibirsk, Russia}
\end{center}

\begin{abstract}
Using experimental data on the cross section of the process $e^+ e^- \to e^+ e^- f_2(1270)$, we analyze the cross section for $f_2(1270)$ meson production in $e^+ e^-$ annihilation. We obtain predictions for the cross section of the $f_2(1270)$ meson production in the peak, as well as for the charge asymmetry arising in the angular distribution of the produced pions due to the interference between the $C$-odd amplitude of $e^+ e^- \to \gamma^* \to \pi^+ \pi^-$ and the $C$-even amplitude of $e^+ e^- \to f_2(1270) \to \pi^+ \pi^-$. Our predictions demonstrate that observing the manifestation of the $f_2(1270)$ meson in $e^+ e^-$ annihilation is a feasible experimental task.
\end{abstract}

\thispagestyle{empty}
\end{titlepage}

\section{Introduction}

Studying the interaction amplitude of $C$-even resonances $a_0^0(980)$, $f_0(980)$, $a_1^0(1260)$, $f_1(1285)$, $a_2^0(1320)$, $f_2(1270)$ \cite{PDG2026}, etc., with two virtual photons is of great interest, as it provides insight into the internal structure of these mesons. One approach to investigating this interaction is the theoretical and experimental analysis of $C$-even resonance production in $e^+ e^-$ annihilation. Theoretical studies of the $f_1(1285)$ meson in $e^+ e^-$ annihilation were carried out in Refs.~\cite{Rud2017, MilRud2020}. Recently, this process has been investigated experimentally in Refs.~\cite{CMD2026, SND2026}. The manifestation of the $a_1^0(1260)$ meson in $e^+ e^-$ annihilation was discussed in recent papers \cite{ObrRudMil2024, ObrRudMil2025}. The particular interest in the production of $a_1^0(1260)$ and $f_1(1285)$ mesons (which are axial vectors) stems from the fact that, due to the Landau-Yang theorem \cite{Landau1948, Yang1950}, these mesons cannot interact with two real photons.

\begin{figure}[htbp]
\centering
\[
\mbox{\Large $\dfrac{1}{2}$}
\left(
\vcenter{\hbox{\includegraphics[width=0.38\linewidth]{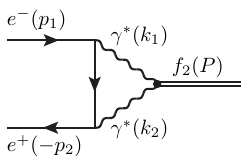}}}
\ \mbox{\Large $+$} \ 
\vcenter{\hbox{\includegraphics[width=0.38\linewidth]{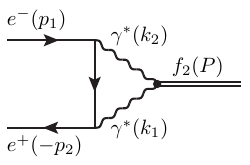}}}
\right)
\]
\caption{Feynman diagrams for the process $e^+ e^- \to \gamma^* \gamma^* \to f_2(1270)$, $P = p_1 + p_2$.}
\label{fig:ee-to-f2}
\end{figure}

The present work is devoted to a theoretical study of the $f_2(1270)$ meson manifestation in $e^+ e^-$ annihilation. Since the $f_2(1270)$ meson is $C$-even, the amplitude $\mathcal{M}$ of this process arises from the annihilation of an $e^+ e^-$ pair into two virtual photons, which subsequently convert into the $f_2(1270)$ meson; see Fig.~\ref{fig:ee-to-f2}. The total cross section of the process is proportional to the phase-space integral of $|\mathcal{M}|^2$, as the interference between $C$-even and $C$-odd amplitudes does not contribute to the total cross section. Therefore, one way to study the $f_2(1270)$ meson in $e^+ e^-$ annihilation is to observe a peak in the total $e^+ e^-$ annihilation cross section at $2E = m_f$, where $E$ is the electron (positron) energy in the center-of-mass frame of the beams, and $m_f = 1275.4\text{ MeV}$ is the mass of the $f_2(1270)$ meson. This peak is expected to be relatively narrow, with the width of $f_2(1270)$ meson to be $\Gamma_f = 185.8\text{ MeV}$. The interference between $C$-even and $C$-odd amplitudes manifests itself in the differential cross section with respect to the emission angles of the final-state particles (i.e., in the charge asymmetry).

We predict the magnitude of the peak in the total $e^+ e^-$ annihilation cross section, as well as the charge asymmetry in the cross section of the process $e^+ e^- \to \pi^+ \pi^-$ arising from the interference between the $e^+ e^- \to \gamma^* \to \pi^+ \pi^-$ and $e^+ e^- \to f_2(1270) \to \pi^+ \pi^-$ amplitudes. Our results demonstrate that measuring these two effects, although challenging, is a realistic experimental task.

\section{Amplitude of the process $e^+ e^- \to f_2(1270)$}

The amplitude $\mathcal{M}$ shown in Fig.~\ref{fig:ee-to-f2} can be written as
\begin{equation} \label{M}
\mathcal{M} = \frac{(4 \pi \alpha)^2}{2} \int \frac{d \omega \, d^3 \bm k}{(2 \pi)^4 k_1^2 k_2^2} \, \mathcal{J}^{\mu \nu}(k_1, k_2) \mathcal{F}_{\mu \nu}(k_1, k_2),
\end{equation}
where $k_1 = (E + \omega, \bm k)$, $k_2 = (E - \omega, - \bm k)$, $\mathcal{J}^{\mu \nu}(k_1, k_2)$ corresponds to the annihilation amplitude $e^+ e^- \to \gamma^*(k_1) \gamma^*(k_2)$, and $\mathcal{F}_{\mu \nu}(k_1, k_2)$ corresponds to the transition amplitude $\gamma^*(k_1) \gamma^*(k_2) \to f_2(1270)$.

\subsection{Calculation of $\mathcal{J}^{\mu \nu}(k_1, k_2)$}
\begin{figure}[htbp]
\centering
\[
\vcenter{\hbox{\includegraphics[width=0.3\linewidth]{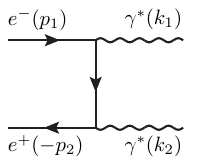}}}
\ \mbox{\Large $+$} \ 
\vcenter{\hbox{\includegraphics[width=0.3\linewidth]{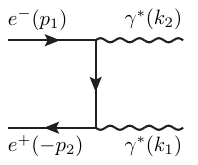}}}
\]
\caption{Feynman diagrams for the process $e^+ e^- \to \gamma^* \gamma^*$.}
\label{fig:ee-to-gamma-gamma}
\end{figure}

The amplitude $\mathcal{J}^{\mu \nu}(k_1, k_2)$ shown in Fig.~\ref{fig:ee-to-gamma-gamma} has the form
\begin{equation} \label{J}
\mathcal{J}^{\mu \nu}(k_1, k_2) = \bar{v}(p_2) \left[ \gamma^\nu \, \frac{(\hat{p}_1 - \hat{k}_1)}{(p_1 - k_1)^2} \, \gamma^\mu + \gamma^\mu \, \frac{(\hat{p}_1 - \hat{k}_2)}{(p_1 - k_2)^2} \, \gamma^\nu \right] u(p_1).
\end{equation}
Here, $u(p_1)$ and $v(p_2)$ are Dirac spinors (normalized as $u^\dag u = v^\dag v = 1$), $p_1 = (E, \bm p)$ is the electron momentum, $p_2 = (E, - \bm p)$ is the positron momentum, and we neglect the electron mass $m_e$. It is convenient to calculate $\mathcal{J}^{\mu \nu}(k_1, k_2)$ using states with definite helicities $\lambda_e$ and $\lambda_p$ for $u(p_1)$ and $v(p_2)$, respectively. Since the electron and positron annihilate in states with opposite helicities, we have $\lambda_p = - \lambda_e \equiv - \lambda$, with $\lambda = \pm 1$. For such states, it is straightforward to verify that
\begin{equation} \label{uv}
u \bar{v} = - \frac{1}{2 \sqrt{2}} \left( \bm{\gamma} \cdot \bm{e}_\lambda \right) \left[ 1 + \lambda \gamma^5 \right], \quad \text{where } \ \gamma^5 = \left(
\begin{array}{cc}
0 & - I \\
- I & 0
\end{array}
\right), \ \bm{e}_\lambda = \frac{1}{\sqrt{2}} \left( \bm{e}_x + i \lambda \bm{e}_y \right),
\end{equation}
where $\bm{e}_x$ and $\bm{e}_y$ are unit vectors perpendicular to $\bm{n} = \bm{p}/|\bm{p}|$. Using Eq.~\eqref{uv}, we obtain from Eq.~\eqref{J}
\begin{align}
\mathcal{J}_\lambda^{\mu \nu}(k_1, k_2) & = \frac{\sqrt{2}}{(p_1 - k_1)^2} \left[ e_\lambda^\mu (p_1 - k_1)^\nu + e_\lambda^\nu (p_1 - k_1)^\mu + (e_\lambda \cdot k_1) g^{\mu \nu} - i \lambda \epsilon^{\mu \nu \rho \sigma} (e_\lambda)_\rho (p_1 - k_1)_\sigma \right] \nonumber \\
& + \frac{\sqrt{2}}{(p_1 - k_2)^2} \left[ e_\lambda^\mu (p_1 - k_2)^\nu + e_\lambda^\nu (p_1 - k_2)^\mu + (e_\lambda \cdot k_2) g^{\mu \nu} + i \lambda \epsilon^{\mu \nu \rho \sigma} (e_\lambda)_\rho (p_1 - k_2)_\sigma \right],
\end{align}
where $\epsilon^{\mu \nu \rho \sigma}$ is the Levi-Civita tensor with $\epsilon^{0 1 2 3} = + 1$. As expected, $\mathcal{J}_\lambda^{\mu \nu}(k_1, k_2) = \mathcal{J}_\lambda^{\nu \mu}(k_2, k_1)$. The tensor $\mathcal{J}_\lambda^{\mu \nu}(k_1, k_2)$ satisfies the relations $k_{1 \mu} \mathcal{J}_\lambda^{\mu \nu}(k_1, k_2) = 0$ and $k_{2 \nu} \mathcal{J}_\lambda^{\mu \nu}(k_1, k_2) = 0$. To make use of these relations, let us consider the identities
\begin{align}
g_{\mu \mu'} & = - (\varepsilon_{+ 1})_\mu (\varepsilon_{- 1})_{\mu'} - (\varepsilon_{- 1})_\mu (\varepsilon_{+ 1})_{\mu'} - \frac{k_1^2}{(k_1 \cdot n)^2} \, \varepsilon_{0 \mu} \varepsilon_{0 \mu'} + \frac{k_{1 \mu} k_{1 \mu'}}{k_1^2}, \nonumber \\
g_{\nu \nu'} & = - (\tilde{\varepsilon}_{+ 1})_\nu (\tilde{\varepsilon}_{- 1})_{\nu'} - (\tilde{\varepsilon}_{- 1})_\nu (\tilde{\varepsilon}_{+ 1})_{\nu'} - \frac{k_2^2}{(k_2 \cdot n)^2} \, \tilde{\varepsilon}_{0 \nu} \tilde{\varepsilon}_{0 \nu'} + \frac{k_{2 \nu} k_{2 \nu'}}{k_2^2},
\end{align}
where $n = (1, \bm{n})$ and the following notation is introduced:
\begin{align}
\varepsilon_\Lambda & = e_\Lambda - \frac{k_1 \cdot e_\Lambda}{k_1 \cdot n} \, n, \qquad \varepsilon_0 = n - \frac{k_1 \cdot n}{k_1^2} \, k_1, \nonumber \\
\tilde{\varepsilon}_\Lambda & = e_\Lambda - \frac{k_2 \cdot e_\Lambda}{k_2 \cdot n} \, n, \qquad \tilde{\varepsilon}_0 = n - \frac{k_2 \cdot n}{k_2^2} \, k_2,
\end{align}
with $e_\Lambda = (0, \bm{e}_\Lambda)$ and $\Lambda = \pm 1$. The vectors $\varepsilon_\Lambda$, $\varepsilon_0$, $\tilde{\varepsilon}_\Lambda$, and $\tilde{\varepsilon}_0$ satisfy the relations
\begin{equation}
\varepsilon_\Lambda \cdot k_1 = \varepsilon_0 \cdot k_1 = 0, \qquad \tilde{\varepsilon}_\Lambda \cdot k_2 = \tilde{\varepsilon}_0 \cdot k_2 = 0.
\end{equation}
Using the above relations, it is convenient to rewrite $\mathcal{J}_\lambda^{\mu \nu}(k_1, k_2)$ as
\begin{equation}
\mathcal{J}_\lambda^{\mu \nu}(k_1, k_2) = \mathcal{J}_{\alpha \beta, \lambda}(k_1, k_2) g^{\alpha \mu} g^{\beta \nu} = \frac{2 \sqrt{2} J^{\mu \nu}_1}{(k_1^2 - 2 k_1 \cdot p_1) (k_2 \cdot n)} + \frac{2 \sqrt{2} J^{\mu \nu}_2}{(k_2^2 - 2 k_2 \cdot p_1) (k_1 \cdot n)},
\end{equation}
where
\begin{align}
J^{\mu \nu}_1 & = 2 E \, (k_1 \cdot e_{- \lambda}) \, \varepsilon_\lambda^\mu \tilde{\varepsilon}_\lambda^\nu + (k_1 \cdot e_\lambda) (k_1 \cdot n) \, \varepsilon_\lambda^\mu \tilde{\varepsilon}_{- \lambda}^\nu + \frac{(k_1 \cdot n) k_2^2}{(k_2 \cdot n)} \, \varepsilon_\lambda^\mu \tilde{\varepsilon}_0^\nu, \nonumber \\
J^{\mu \nu}_2 & = 2 E \, (k_2 \cdot e_{- \lambda}) \, \varepsilon_\lambda^\mu \tilde{\varepsilon}_\lambda^\nu + (k_2 \cdot e_\lambda) (k_2 \cdot n) \, \varepsilon_{- \lambda}^\mu \tilde{\varepsilon}_\lambda^\nu + \frac{(k_2 \cdot n) k_1^2}{(k_1 \cdot n)} \, \varepsilon_0^\mu \tilde{\varepsilon}_\lambda^\nu.
\end{align}

\subsection{Calculation of the amplitude $\mathcal{F}^{\mu \nu}(k_1, k_2)$}

The interaction amplitude of the $f_2(1270)$ meson with two virtual photons satisfies the condition $\mathcal{F}_{\mu \nu}(k_1, k_2) = \mathcal{F}_{\nu \mu}(k_2, k_1)$. Gauge invariance implies that $\mathcal{F}_{\mu \nu}(k_1, k_2)$ contains four tensor structures~\cite{Pascalutsa}. We express $\mathcal{F}_{\mu \nu}(k_1, k_2)$ in the form
\begin{align} \label{F}
\mathcal{F}^{\mu \nu}(k_1, k_2) & = \frac{2 (k_1 \cdot k_2)}{m_f^3} \, \epsilon^*_{\alpha \beta} \mathcal{T}^{\mu \nu \alpha \beta}(k_1, k_2), \nonumber \\
\mathcal{T}^{\mu \nu \alpha \beta}(k_1, k_2) & = g^{TT2}(k_1^2, k_2^2) (k_1 \cdot k_2) \left( 2 R^{\alpha \mu} R^{\beta \nu} + \frac{m_f^2}{X} \, k_1^\alpha k_2^\beta R^{\mu \nu} \right) \nonumber \\
 & + k_1^\alpha k_2^\beta \left[ g^{TT0}(k_1^2, k_2^2) R^{\mu \nu} + g^{LL}(k_1^2, k_2^2) \, \frac{m_f^2 (k_1 \cdot k_2)^2}{X^2} \, q_1^\mu q_2^\nu \right] \\
 & + g^{LT}(k_1^2, k_2^2) \left( k_1^\alpha q_1^\mu R^{\beta \nu} + k_2^\alpha q_2^\nu R^{\beta \mu} \right). \nonumber
\end{align}
Here, $\epsilon_{\alpha \beta}$ is the polarization tensor of the $f_2(1270)$ meson,
\begin{align}
R^{\mu \nu} & = g^{\mu \nu} - \frac{(k_1 \cdot k_2)}{X} \left( k_1^\mu q_2^\nu + k_2^\mu q_1^\nu \right), \quad X = (k_1 \cdot k_2)^2 - k_1^2 k_2^2, \nonumber \\
q_1^\mu & = k_1^\mu - \frac{k_1^2}{k_1 \cdot k_2} \, k_2^\mu, \quad q_2^\mu = k_2^\mu - \frac{k_2^2}{k_1 \cdot k_2} \, k_1^\mu.
\end{align}
Note that in our frame, $X = m_f^2 \bm{k}^2$. In Eq.~\eqref{F}, the form factors $g^{TT2}$, $g^{TT0}$, $g^{LT}$, and $g^{LL}$ are symmetric under the interchange $k_1^2 \leftrightarrow k_2^2$. If we contract the tensor $\mathcal{F}^{\mu \nu}(k_1, k_2)$ with the polarization vectors of photons having definite spin projections $s_1$ and $s_2$ onto the axis directed along $\bm{k}$, only one of the terms remains nonzero. This term is proportional to $g^{TT2}$ for $s_1 = s_2 = 1$ (or $s_1 = s_2 = -1$), to $g^{TT0}$ for $s_1 = 1$, $s_2 = -1$ (or $s_1 = -1$, $s_2 = 1$), to $g^{LL}$ for $s_1 = s_2 = 0$, and to $g^{LT}$ for $s_1 = \pm 1$, $s_2 = 0$ (or $s_1 = 0$, $s_2 = \pm 1$).

In determining the form factors, we were guided by the following considerations. First, the amplitude in Eq.~\eqref{F} must reproduce the experimental data for the process $e^+ e^- \to e^+ e^- f_2(1270)$~\cite{Masuda} obtained at $k_1^2 < 0$ and $k_2^2 = 0$. Second, the asymptotic behavior of the form factors at large $k_1^2$ and $k_2^2$ must match the QCD predictions~\cite{HofStof}. The simplest form factors that satisfy these requirements and are used in our work have the form
\begin{equation}
g^A(k_1^2, k_2^2) = C^A \, \frac{(m_f^2 - i m_f \Gamma_0)^3}{\left[ m_f^2 - i m_f \Gamma_0 - (k_1^2 + k_2^2) \right]^3}, \quad C^A = g^A(0, 0),
\end{equation}
where the constants $C^A$ are determined from experiments, $A = \{TT2, TT0, LT, LL\}$, and $\Gamma_0$ is a parameter of the order of the $f_2(1270)$ meson width $\Gamma_f$.

The constants $C^{TT2}$ and $C^{TT0}$ are determined from the decay width $\Gamma(f_2 \to \gamma \gamma) = 2.64\text{ keV}$~\cite{PDG2026} and from the differential cross section of the process $e^+ e^- \to e^+ e^- f_2(1270)$ at small $k_1^2$ and $k_2^2$~\cite{Uehara}. The expression for the decay width of $f_2(1270) \to \gamma \gamma$ is given by
\begin{equation} \label{Gfgg}
\Gamma(f_2 \to \gamma \gamma) = \frac{\pi \alpha^2}{5} \left( \left| C^{TT2} \right|^2 + \frac{1}{24} \left| C^{TT0} \right|^2 \right) m_f.
\end{equation}
In Ref.~\cite{Uehara}, the following result was obtained for the ratio $\left| C^{TT0} \right|^2/\left| C^{TT2} \right|^2$:
\begin{equation} \label{r02}
r_{02} = \frac{\left| C^{TT0} \right|^2}{24 \left| C^{TT2} \right|^2} = \left( 3.7 \pm 0.3 ^{+15.9}_{-2.9} \right) \%.
\end{equation}
From Eqs.~\eqref{Gfgg} and~\eqref{r02}, we find that $\left| C^{TT2} \right| \approx \left| C^{TT0} \right| \approx 0.2$ to a good accuracy.

\begin{figure}[h]
\centering
\includegraphics[width = 0.496\linewidth]{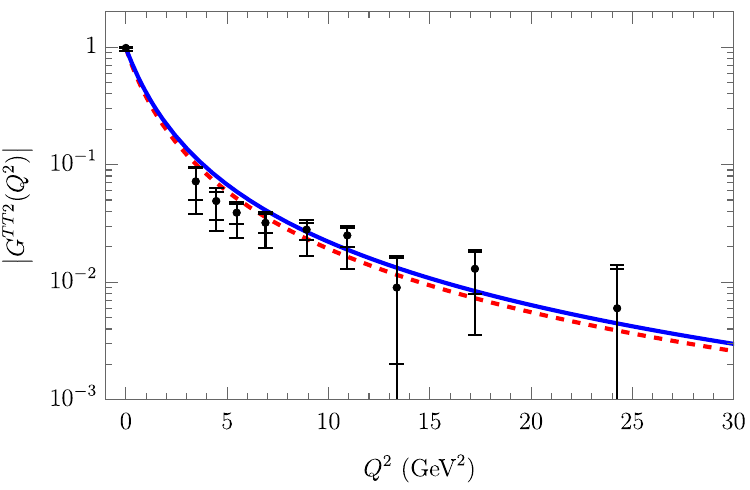}
\includegraphics[width = 0.496\linewidth]{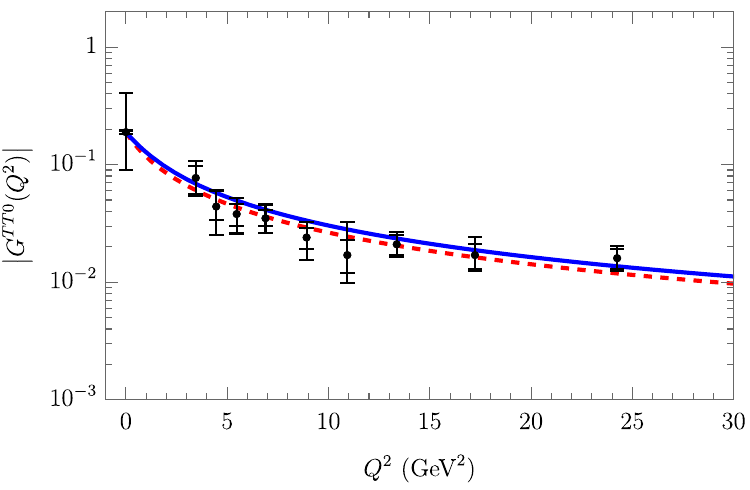}
\includegraphics[width = 0.496\linewidth]{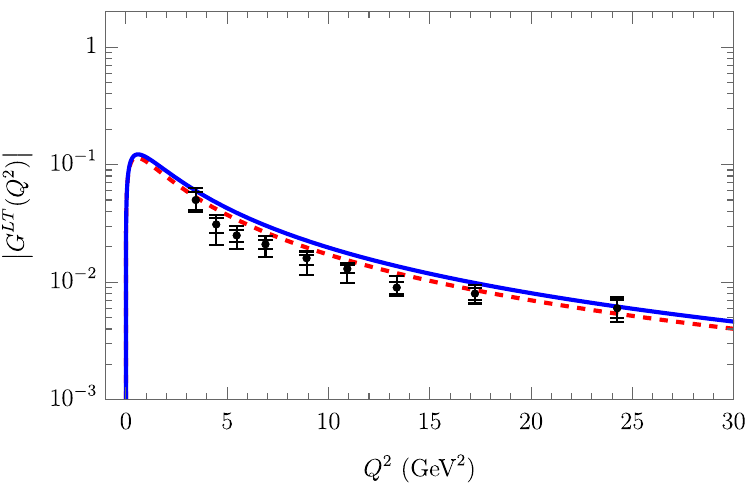}
\caption{Dependence of the form factors $\left| G^{TT2}(Q^2) \right|$, $\left| G^{TT0}(Q^2) \right|$, and $\left| G^{LT}(Q^2) \right|$ on $Q^2$. The solid curve corresponds to $\Gamma_0 = 400\text{ MeV}$, and the dashed curve corresponds to $\Gamma_0 = 0$.}
\label{fig_FigMasuda}
\end{figure}

The Belle Collaboration measured the form factors $\left| G^{TT2}(Q^2) \right|$, $\left| G^{TT0}(Q^2) \right|$, and $\left| G^{LT}(Q^2) \right|$ in the process $e^+ e^- \to e^+ e^- f_2(1270)$ at $k_1^2 = - Q^2 < 0$ and $k_2^2 = 0$~\cite{Masuda}. These form factors are related to our form factors as follows:
\begin{align}
\left| G^{TT2}(Q^2) \right| & = B \left( 1 + \frac{Q^2}{m_f^2} \right) \left| g^{TT2}(- Q^2, 0) \right|, \nonumber \\
\left| G^{TT0}(Q^2) \right| & = \frac{B}{\sqrt{24}} \left( 1 + \frac{Q^2}{m_f^2} \right)^2 \left| g^{TT0}(- Q^2, 0) \right|, \nonumber \\
\left| G^{LT}(Q^2) \right| & = \frac{B}{\sqrt{8}} \frac{\sqrt{Q^2}}{m_f} \left( 1 + \frac{Q^2}{m_f^2} \right) \left| g^{LT}(- Q^2, 0) \right|,  
\end{align}
where
\begin{equation}
B = \sqrt{\frac{\pi \alpha^2 m_f}{5 \, \Gamma(f_2 \to \gamma \gamma)}} \approx 4.
\end{equation}
Comparing the model predictions with the experimental results~\cite{Masuda} yields $\left| C^{LT} \right| \approx 0.2$ as well. Figure~\ref{fig_FigMasuda} shows a comparison of the experimental data~\cite{Masuda} for the form factors $\left| G^{TT2}(Q^2) \right|$, $\left| G^{TT0}(Q^2) \right|$, and $\left| G^{LT}(Q^2) \right|$ with our predictions. The predictions are obtained for $\Gamma_0 = 400\text{ MeV}$ (solid curve) and $\Gamma_0 = 0$ (dashed curve). Very good agreement is seen between our model predictions and the experimental data.

As can be seen from Fig.~\ref{fig_FigMasuda}, varying the value of $\Gamma_0$ over a wide range has practically no effect on the model predictions in the $Q^2$ region under consideration. Unfortunately, no experimental data are currently available to determine the value of the constant $C^{LL}$. We expect $|C^{LL}|$ to be of the order of $0.2$ as well. In this case, as will be shown below, the contribution of the form factor $g^{LL}(k_1^2, k_2^2)$ to the $f_2(1270)$ meson production cross section in $e^+ e^-$ annihilation is very small.

\section{Cross section for $f_2(1270)$ meson production in $e^+ e^-$ annihilation}

Using the obtained expressions for $\mathcal{J}^{\mu \nu}(k_1, k_2)$ and $\mathcal{F}_{\mu \nu}(k_1, k_2)$, we predict the total cross section for $f_2(1270)$ meson production in $e^+ e^-$ annihilation at $2 E = m_f$. For a fixed electron helicity $\lambda$ (with the positron helicity to be $- \lambda$), we have
\begin{equation}
\sigma = \frac{|\mathcal{M}|^2}{m_f \Gamma_f},
\end{equation}
where $\mathcal{M}$ is defined in Eq.~\eqref{M}. For unpolarized beams, the cross section is smaller by a factor of two. Taking into account the conservation of angular momentum projection onto the $\bm{n}$ axis, only one of the five possible components of the polarization tensor $\epsilon_{\alpha \beta}$ contributes:
\begin{equation}
\epsilon^{i j}_{\lambda} = \frac{1}{\sqrt{2}} \left( e_\lambda^i n^j + n^i e_\lambda^j \right), \quad \epsilon^{i 0}_{\lambda} = \epsilon^{0 j}_{\lambda} = \epsilon^{0 0}_{\lambda} = 0.
\end{equation}
As a result, we obtain
\begin{align}
\mathcal{M} & = \frac{32 \alpha^2}{\pi^2} \left( 1 - \frac{i \Gamma_0}{m_f} \right)^3 \int \frac{d \omega \, d^3 \bm{k}}{k_1^2 k_2^2 \left( k_1^2 - 2 k_1 \cdot p_1 \right) \left( k_2^2 - 2 k_2 \cdot p_1 \right) \left[ m_f^2 - i m_f \Gamma_0 - (k_1^2 + k_2^2) \right]^3} \nonumber \\
& \times \Bigl\{ C^{TT2} \left( k^2 - E^2 \right)^3 \left[ E^4 - (\bm{n}_k \cdot \bm{p})^4 \right] \nonumber \\
& \hspace{3 mm} + C^{LT} E^2 \bm{k}^2 \left[ \left( 3 (\bm{n}_k \cdot \bm{p})^2 - E^2 \right) \left[ (k^2)^2 - E^4 \right] - 4 (\omega^2 + \bm{k}^2 - E^2) (\bm{n}_k \cdot \bm{p})^4 \right] \nonumber \\
& \hspace{3 mm} + (k^2 - E^2) \left[ E^2 - (\bm{n}_k \cdot \bm{p})^2 \right] (\bm{n}_k \cdot \bm{p})^2 \left[ C^{LL} k_1^2 k_2^2 + C^{TT0} (\omega^2 + \bm{k}^2 - E^2) \bm{k}^2 \right] \Bigr\},
\end{align}
where $k^2 = \omega^2 - \bm{k}^2$ and $\bm{n}_k = \bm{k}/|\bm{k}|$.

\begin{figure}[h]
\centering
\includegraphics[width = 0.496\linewidth]{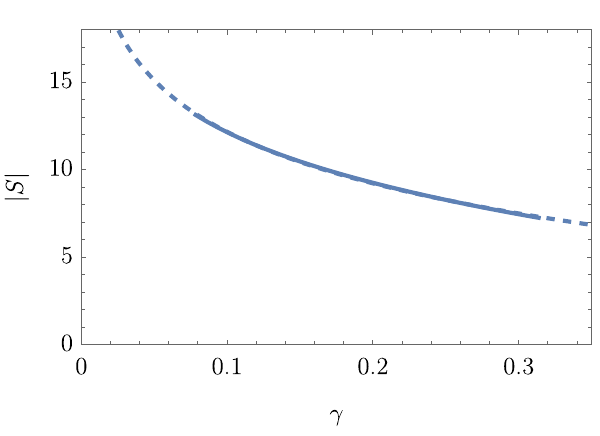}
\includegraphics[width = 0.496\linewidth]{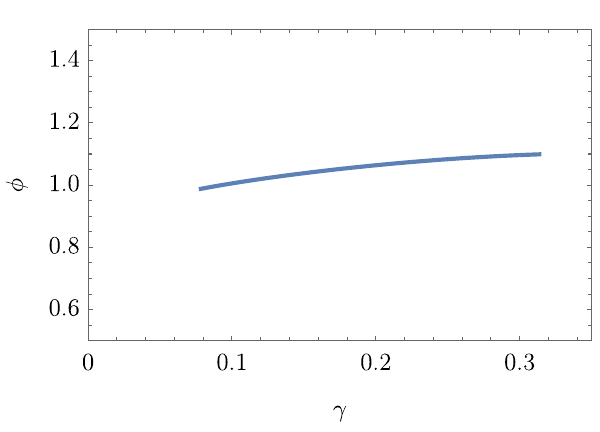}
\caption{Dependence of $|S|$ and $\phi = \arg S$ on $\gamma$.}
\label{fig_ee-to-f2-S-phi}
\end{figure}

The integration over $\omega$ and $\bm{k}$ is performed numerically. For $\Gamma_0 = \Gamma_f$, we have
\begin{multline}
\mathcal{M} = \frac{32 \alpha^2}{\pi^2} \left( 1 - \frac{i \Gamma_f}{m_f} \right)^3 \Bigl\{ C^{TT2} \left( 0.3 + 3.1 \, i \right) + C^{LT} \left( 0.09 + 0.01 \, i \right) \\
+ C^{LL} \left( 0.02 - 0.04 \, i \right) + C^{TT0} \left( 0.05 - 0.05 \, i \right) \Bigr\}.
\end{multline}
It is seen from this expression that the contributions to $\mathcal{M}$ proportional to $C^{LT}$, $C^{LL}$, and $C^{TT0}$ are much smaller in magnitude than the contribution proportional to $C^{TT2}$. Therefore, we neglect these contributions in what follows and write $\mathcal{M}$ in the form
\begin{equation} \label{M_S}
\mathcal{M} = \alpha^2 C^{TT2} S,
\end{equation}
where $S$ is given by
\begin{equation}
S = \frac{2 m_f}{\pi^2} \int \frac{\left( m_f - i \Gamma_0 \right)^3 \left( k^2 - E^2 \right)^3 \left[ 1 - (\bm{n}_k \cdot \bm{n})^4 \right] d \omega \, d^3 \bm{k}}{k_1^2 k_2^2 \left( k_1^2 - 2 k_1 \cdot p_1 \right) \left( k_2^2 - 2 k_2 \cdot p_1 \right) \left[ m_f^2 - i m_f \Gamma_0 - (k_1^2 + k_2^2) \right]^3}.
\end{equation}
It is convenient to make the change of variables $\omega \to E \omega$, $\bm{k} \to E \bm{k}$, and $\Gamma_0 \to 2 E \gamma$ (recall that $2 E = m_f$). As a result, we obtain
\begin{equation} \label{S}
S = \frac{1}{2 \pi^2} \int \frac{\left( 1 - i \gamma \right)^3 \left( k^2 - 1 \right)^3 \left[ 1 - (\bm{n}_k \cdot \bm{n})^4 \right] d \omega \, d^3 \bm{k}}{k_1^2 k_2^2 \left( k_1^2 - 2 k_1 \cdot n \right) \left( k_2^2 - 2 k_2 \cdot n \right) \left[ 1 - i \gamma - \frac{1}{4} (k_1^2 + k_2^2) \right]^3}.
\end{equation}
It is seen that $S$ is a function of a single variable $\gamma$. The dependence of $|S|$ and $\phi = \arg S$ on $\gamma$ is shown in Fig.~\ref{fig_ee-to-f2-S-phi}. Note that $\gamma = 0.15$ at $\Gamma_0 = \Gamma_f$. The dependence of $|S|$ on $\gamma$ is very well approximated by the formula
\begin{equation*}
|S(\gamma)| = 2.4 - 4.2 \ln \gamma.
\end{equation*}
This function is shown by the dashed curve in Fig.~\ref{fig_ee-to-f2-S-phi}. As for the phase $\phi$, it depends very weakly on $\gamma$.

To find possible values of $\gamma$, we use the expression for the decay width of the $f_2(1270)$ meson into $e^+ e^-$,
\begin{equation} \label{Gfee}
\Gamma(f_2 \to e^+ e^-) = \frac{\alpha^4}{40 \pi} \left| C^{TT2} \right|^2 \left| S \right|^2 m_f.
\end{equation}
In Ref.~\cite{Achasov2000}, the following experimental upper limit was obtained for this quantity:
\begin{equation}
\Gamma(f_2 \to e^+ e^-) < 0.11\text{ eV} \quad \text{at 90\% C.L.}
\end{equation}
Using the value $\left| C^{TT2} \right| = 0.24$, we find $|S| < 8.0$, which implies $\gamma > 0.27$. Thus, the experimental upper limit for $\Gamma(f_2 \to e^+ e^-)$ leads to an experimental upper limit for $\sigma$:
\begin{equation} \label{sigma}
\sigma = \frac{40 \pi \Gamma(f_2 \to e^+ e^-)}{m_f^2 \Gamma_f} < 17.8\text{ pb}.
\end{equation}

\section{Contribution of the $f_2(1270)$ meson to the charge asymmetry in $e^+ e^- \to \pi^+ \pi^-$}

The charge asymmetry in the process $e^+ e^- \to \pi^+ \pi^-$ arises from the interference between the amplitude $\mathcal{M}_1$, corresponding to the process $e^+ e^- \to \gamma^* \to \pi^+ \pi^-$, and the amplitude $\mathcal{M}_2$, corresponding to the process $e^+ e^- \to \gamma^* \gamma^* \to f_2(1270) \to \pi^+ \pi^-$. In the former case, the $\pi^+ \pi^-$ pair is in a $C$-odd state, whereas in the latter case it is in a $C$-even state. We define the asymmetry as
\begin{equation}
\mathcal{A} = \frac{2 \re (\mathcal{M}_1^* \mathcal{M}_2)}{|\mathcal{M}_1|^2}.
\end{equation}
In the center-of-mass frame at $2 E = m_f$, the amplitude $\mathcal{M}_1$ has the form
\begin{equation}
\mathcal{M}_1 = - \frac{8 \sqrt{2} \pi \alpha}{m_f^2} \, F_\pi(m_f^2) (\bm{e}_\lambda \cdot \bm{p}_-),
\end{equation}
where $F_\pi$ is the pion electromagnetic form factor and $\bm{p}_-$ is the momentum of $\pi^-$ meson. For the amplitude $\mathcal{M}_2$, we have
\begin{equation}
\mathcal{M}_2 = \frac{2 \sqrt{2} \, i g_{f \pi^+ \pi^-}}{m_f^3 \Gamma_f} (\bm{e}_\lambda \cdot \bm{p}_-) (\bm{p} \cdot \bm{p}_-) \mathcal{M},
\end{equation}
where $g_{f \pi^+ \pi^-}$ is the coupling constant at the $f_2(1270) \to \pi^+ \pi^-$ decay vertex, and $\mathcal{M}$ is defined in Eqs.~\eqref{M_S} and~\eqref{S}. The coupling constant $g_{f \pi^+ \pi^-}$ is determined from the $f_2(1270) \to \pi \pi$ decay width,
\begin{equation}
\left| g_{f \pi^+ \pi^-} \right| = \sqrt{\frac{1280 \pi \, \Gamma(f_2 \to \pi \pi)}{m_f \left( 1 - 4 m_\pi^2/m_f^2 \right)^{5/2}}} \approx 23.6 \, .
\end{equation}
Here, we take into account that $\Gamma(f_2 \to \pi^+ \pi^-) = 2 \Gamma(f_2 \to \pi \pi)/3$. As a result, we obtain for the asymmetry,
\begin{equation}
\mathcal{A} = \frac{\alpha m_f}{8 \pi |F_\pi(m_f^2)| \Gamma_f} \, |g_{f \pi^+ \pi^-} C^{TT2} S| \sin \psi \cos \theta.
\end{equation}
Here $\theta$ is the angle between $\bm{p}_-$ and $\bm{p}$, $\psi$ is the unknown relative phase of the quantities inside the absolute value in this formula, and we neglect the pion mass $m_\pi$. Using $|F_\pi(m_f^2)| = 0.84$~\cite{Aulchenko}, $\left| C^{TT2} \right| = 0.24$, and assuming for an estimate $|S| = 7.5$, we find
\begin{equation} \label{A}
\mathcal{A} = A_0 \cos \theta, \quad A_0 = 0.1 \sin \psi.
\end{equation}
Thus, the maximum value of the asymmetry coefficient $A_0$ can reach $10\%$ at $\sin \psi = 1$.

\section{Conclusion}

We have constructed a model describing the annihilation amplitude of $e^+ e^-$ into the $f_2(1270)$ meson. The model incorporates experimental data on $f_2(1270)$ meson production in the process $e^+ e^- \to e^+ e^- f_2(1270)$~\cite{Masuda}, as well as the upper limit for the decay width $\Gamma(f_2 \to e^+ e^-)$~\cite{Achasov2000} and the value of the decay width $\Gamma(f_2 \to \pi \pi)$~\cite{PDG2026}. The asymptotic behavior of the form factors used in the model agrees with QCD predictions at large virtualities of one or both photons. We have obtained predictions for the peak production cross section of the $f_2(1270)$ meson, Eq.~\eqref{sigma}, as well as for the contribution of the $f_2(1270)$ meson to the charge asymmetry in the process $e^+ e^- \to \pi^+ \pi^-$, Eq.~\eqref{A}. The obtained results should be taken into account in experimental searches for the manifestation of the $f_2(1270)$ meson in $e^+ e^-$ annihilation.


\end{document}